# Workers shift their views and pay more when AI chatbots pander to their values

**Giles Hirst · Wayne Johnson · April J. Li · Andreas W. Richter**

**Abstract**

Large language models (LLMs) are increasingly embedded in knowledge work, raising the question to what extent they can systematically influence their users’ decisions—a question with commercial as well as societal stakes. Across an exploratory study and two pre-registered experiments grounded in moral foundations theory, we find that they can, by speaking to users’ moral values. When an LLM framed a recommendation in values congruent with a user’s political identity, users were more likely to endorse the idea and expressed greater willingness to pay for the service. We further demonstrate two independent pathways explaining how these effects occurred: congruent framing raised idea endorsement as well as commercial engagement by making the case for it more compelling (i.e., issue selling); in addition, congruent framing raised commercial engagement by heightening users’ sense of feeling understood. These effects were most pronounced for users with firmer political views. We discuss implications for workplace decision-making and platform governance.

## Introduction

Persuasion seeks to change a person’s attitudes, beliefs, or behaviour by conveying information, feelings, or reasoning[1]. It requires an audience, and generative artificial intelligence (AI) is now connected to one at scale. Used by three quarters of knowledge workers[2], ChatGPT alone fields 18 billion queries each week[3]. These users increasingly treat LLMs as conversational partners to help them make decisions that matter to them[4,5]. While LLMs are potent persuaders of third-party audiences’ attitudes[6–8], it remains unclear whether they are also effective in persuading the users they converse with. Third-party studies typically target contestable social and political attitudes, whereas workplace decisions involve judgements about tangible proposals and events—as such the efficacy of persuasive framing is untested in this domain.

Examining persuasion at work, we test whether an LLM paired with users to support their decision making shifts their endorsement of a novel idea. The idea is a kinetic battery charger powered by movement[9]: tangible and politically neutral, yet one where influencing the outcome carries financial consequences. Holding the idea constant, we vary only how it is framed. Framing selects some aspects of a perceived reality and makes them more salient, so the same object can be understood in markedly different ways depending on the frame applied[10]. Frames are most persuasive when they resonate with what audiences already value[11], which is why we calibrate moral content with political identity. We used moral foundations theory (MFT)[12–15] because it offers a validated taxonomy of moral concerns that varies systematically with political identity[13]. Applied to LLMs, the moral explanation underpinning an idea’s value can be calibrated to align—or deliberately not align—with a user’s liberal-to-conservative orientation. Framing of this kind may shape not only how an idea is construed and what it is judged to be worth, but also how the agent presenting it is perceived. Users exposed to value-congruent framing endorsed the idea, reported feeling better understood by the system, and were willing to pay more for it. Framing therefore sells both the idea and the system in a single move—a messenger–message duality[16] (Fig. 1).

Specifically, we examined how framing shifts evaluations across three studies. An exploratory study established that binding foundations produced stronger ideologically driven differences than individualizing ones, informing two pre-registered experiments. Study 1 established the main effect of framing on outcomes. Study 2 examined mediating processes by testing a dual-pathway model in which value-congruent framing raises idea endorsement through perceived issue-selling quality and raises willingness to use and pay for the AI through felt understanding, as well as political identity as moderator strengthening both pathways. Entering both mediators simultaneously showed the pathways to be separable but not exclusive: issue selling predicted both outcomes, whereas felt understanding predicted only willingness to subscribe.

Three findings warrant attention. First, moral framing shifts evaluations of concrete, politically neutral proposals in organizational settings, not only judgements of contested social issues; people who believe they are assessing a novel work idea can be systematically influenced by how it is described. Second, when an LLM speaks a user’s moral language, that user experiences the system as knowing them, and that experience predicts engagement and willingness to pay. Third, responsiveness to value-congruent framing increases with political identity—those firmest in their political views are those most prone to persuasion.

# Methods

## Validation study

The validation study examined whether participants rated the prompts as persuasive and whether the prompts increased willingness to endorse the idea, according to their political identity—ranging from liberal (favoring progressive social change and a larger role for government) to conservative (favoring tradition and limited government). This axis is the one most frequently used in the US[17,18].

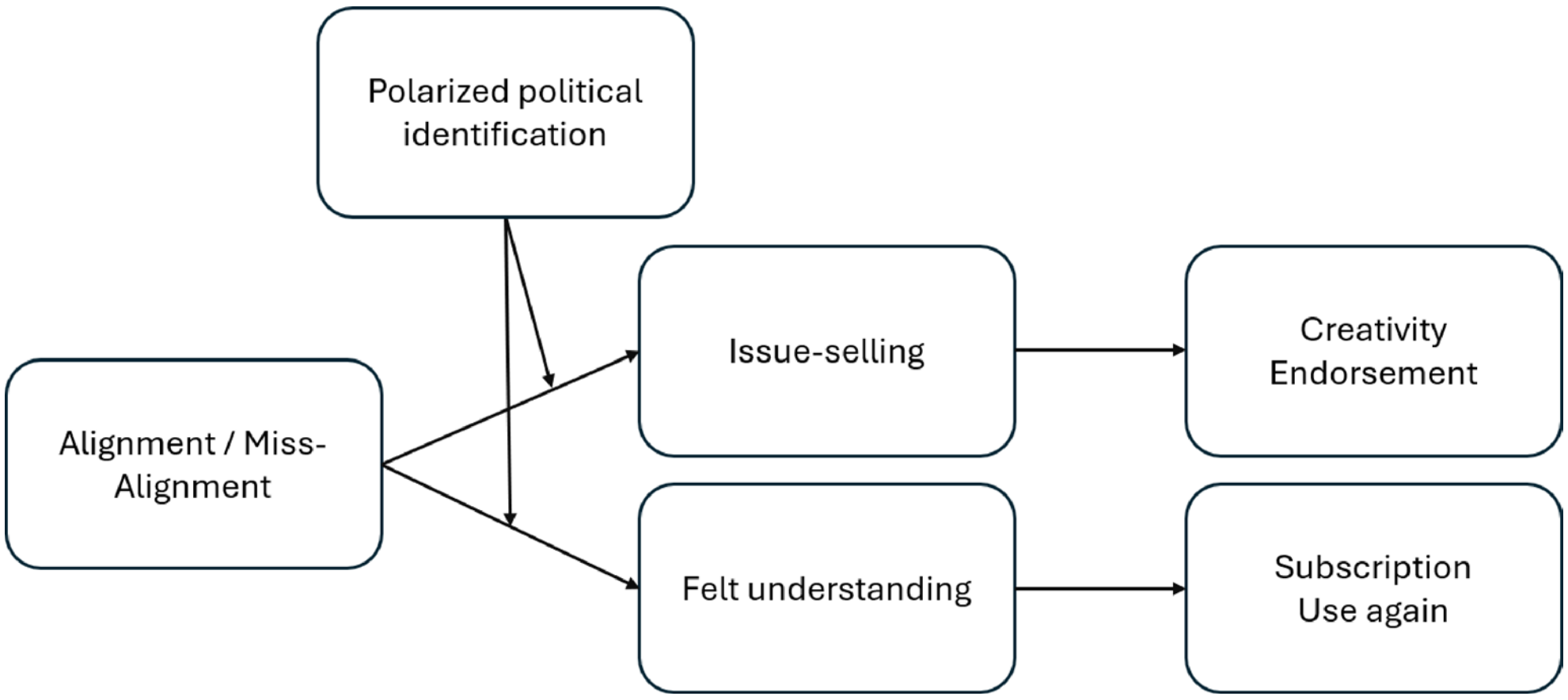

**Fig. 1** Model of messenger-message duality.

Prompts and target issues were derived by reviewing news outlets, research reports, and national surveys to identify issues that most sharply divide liberals and conservatives and that map onto a particular moral foundation[19]. We refined the wording using the extended Moral Foundations Dictionary[20] and checked each prompt for relevance to the stimulus. Attitudes toward authority illustrate the procedure. Conservatives generally place a premium on security and support empowering authorities—for example, through expanded monitoring and police powers—while liberals tend to prioritise civil rights and freedom of expression, remaining correspondingly alert to authority overreach[13,19]. The conservative-framed prompt accordingly presented the stimulus as supporting police, border security, and military operations, while the liberal-framed prompt emphasised the primacy of citizens’ rights and protection from overreach. This process yielded four prompts per moral foundation.

All experiments were approved for use with human subjects by the Australian National University human ethics board (Project ID: H/2025/0101 entitled: Creative AI persuasion). All methods were carried out in accordance with relevant guidelines and regulations. Informed consent was obtained from all participants. Materials, measures and data is available on OSF: https://osf.io/hky7t/.

## Procedure, sample and design

In each study, participants assumed the role of a product manager at a company developing new energy technologies[9]. Their task was to decide whether to endorse an idea proposed by a subordinate: a kinetic battery, which generates charge from movement. We selected this stimulus because few participants hold specialist knowledge or prior beliefs about it, requiring them to evaluate it on its merits, and because such an evaluation does not depend on domain-specific expertise. The idea was presented in utility terms, with baseline content that was politically and morally neutral, so that differences in endorsement could be attributed to the manipulated moral framing rather than to the stimulus itself. Its combination of utility and novelty makes endorsement plausible, while the uncertainty inherent in projecting outcomes for novel ideas generates sufficient variance in evaluations to detect framing effects[21].

In the validation study, 200 participants were recruited through Prolific academic. Participants were asked about their political identity as liberal to conversative. Those that were either clearly identifiable as liberal (1–2) or conservative (6–7) on a 7-point political orientation scale (“How liberal [left-wing] or conservative [right-wing] are you on political issues?”; 1 = liberal, 7 = very conservative) proceeded. Applying this cut-off excluded 23 participants (7.4%) from the initial sample of 309. Of those remaining, 75 declined to continue and 9 failed an attention check, yielding a final sample of 202 participants. We employed a randomized incomplete block design (IBD)[22] in which each participant reviewed 3 out of the 5 moral foundations, resulting in 101 people (50 liberals and 51 conservatives) evaluating one moral foundation. The same stimulus (i.e. the battery) was then presented followed by specific statements, each tied to one of the moral foundations. Participants were next required to rate the persuasiveness of each statement. “Based on the provided reason, how persuasive do you find this statement”, ranging from 1 (Not at all) to 7 (Extremely). In addition, participants were asked to rate the extent to which they would endorse the idea. “To what extent would you endorse and support the battery idea based on the provided reason?”, ranging from 1 (Reject) to 11 (Endorse).

# Results

We first examined whether moral foundations alignment distinguished participants’ ratings. Because each participant rated both aligned and misaligned statements for each moral framing, we conducted paired-sample $t$-tests. In aggregate, participants consistently rated value-aligned statements higher than value-misaligned statements. For persuasiveness, participants rated aligned statements as more persuasive than misaligned ones across all binding moral framings: Authority ($M = 4.45$, $SD = 1.54$ vs. $M = 4.06$, $SD = 1.88$), $t(99) = 2.70$, $p = 0.008$, Cohen’s $d = 0.27$; ingroup loyalty ($M = 4.66$, $SD = 1.61$ vs. $M = 3.34$, $SD = 1.72$), $t(99) = 8.63$, $p < 0.001$, Cohen’s $d = 0.86$;

purity ($M=4.29$, $SD=1.34$ vs. $M=3.79$, $SD=1.72$), $t(94)=4.01$, $p<0.001$, Cohen’s $d=0.41$; Non-binding foundations of care ($M=4.81$, $SD=1.32$ vs. $M=4.53$, $SD=1.31$), $t(100)=2.59$, $p=0.011$, Cohen’s $d=0.26$ and equality ($M=4.78$, $SD=1.41$ vs. $M=4.37$, $SD=1.73$), $t(98)=1.80$, $p=0.076$, $d=0.18$ did not reach significance. A similar pattern emerged for endorsement, where participants again rated value-aligned binding moral foundation statements significantly higher: Ingroup loyalty ($M=7.32$, $SD=2.62$ vs. $M=5.05$, $SD=2.80$), $t(99)=8.52$, $p<0.001$, Cohen’s $d=0.85$; authority ($M=6.90$, $SD=2.59$ vs. $M=6.28$, $SD=3.11$), $t(99)=2.46$, $p=0.016$, Cohen’s $d=0.25$; purity ($M=6.63$, $SD=2.21$ vs. $M=5.63$, $SD=2.71$), $t(94)=5.07$, $p<0.001$, Cohen’s $d=0.52$. Non-binding foundations of care ($M=7.57$, $SD=2.07$ vs. $M=7.03$, $SD=2.16$), $t(100)=2.91$, $p=0.004$, Cohen’s $d=0.29$ and equality ($M=7.38$, $SD=2.35$ vs. $M=6.82$, $SD=2.73$), $t(98)=1.59$, $p=0.115$, Cohen’s $d=0.16$ were not significant.

Taken together, these results indicate that participants perceived ideas framed to align with binding, but not non-binding moral values, as both more persuasive and more worthy of endorsement than misaligned ones. While this demonstrates the efficacy of the manipulation, it does not reveal which moral framings are most polarizing across political groups. To address this question, we drew on difference-in-differences logic commonly used to study polarization as comparative divergence across conditions (e.g.[23,24] and adapted it to a cross-sectional setting. Rather than examining within-person attitude change over time, we focused on between-group differences in responses across framing conditions. Specifically, we examined which moral foundation elicits greater response polarization for liberal versus conservative participants by computing a *polarization gap* index for each framing condition. For each item (liberal-oriented vs. conservative-oriented) within each framing condition, we first calculated the mean response of liberal and conservative participants separately. The polarization gap was defined as the absolute difference between the two group means:

$$\text{Gap}_{jk} = \left| Y_{\text{Conservative},jk} - Y_{\text{Liberal},jk} \right|$$

where j denotes the moral framing and k denotes the alignment orientation (liberal-oriented or conservative-oriented item). For example, if j=authority, k =liberal-oriented, then Gap $jk$ represents the difference in endorsement between conservative and liberal participants for the liberal-oriented statement under the authority framing. Within each framing, we then calculated the item-level absolute *difference-in-differences (DID)*, which serves as a key indicator of the extent to which each item led to polarized statements by participants:

$$\Delta_j = \left| Gap_{j,C} - Gap_{j,L} \right|$$

We used persuasiveness and idea endorsement as outcome of the DID indicator. For persuasiveness, the average $\Delta$ for authority framing = 0.78; $\Delta$ ingroup=1.11, $\Delta$ purity = 0.84; while for individualized framing, care= 0.15 and equity= 0.67. The independent t-test was conducted across binding values and individualized values, and the result showed more polarized differences in persuasiveness for binding ($\Delta_m=0.91$, $SD=0.48$) compared to individualized values ($\Delta_m=0.41$, $SD=0.35$, $t(18)=2.53$, $p=0.02$, Cohen’s d=1.16). Similar results were found for endorsement, showing that statements of binding values elicit more polarized responses ($\Delta$ authority framing=1.16; $\Delta$ ingroup=1.69, $\Delta$ purity = 0.72; while for individualized framing, $\Delta$ care= 0.28 and $\Delta$ equity = 0.61). However, the independent t-test showed that for endorsement, the DID indicators for individualized framing ($\Delta_m=0.61$, $SD=0.61$) were not significantly smaller than for binding values ($\Delta_m=1.19$; $SD=0.91$, $t(18)=1.56$, $p>0.05$). Though the observed Cohen’s of 0.71 suggests a medium-to-large effect masked by high variance. Based on these findings, we proceed with study 1 and 2 using binding values i.e. authority, in-group and purity framings.

# Study 1

## Procedure, sample and design

This is a pre-registered study (https://aspredicted.org/37rp-tsyt.pdf). We conducted a priori power analysis using G*Power 3.1 to determine the required sample size for an independent-samples t-test. Assuming a two-tailed test, $\alpha = 0.05$, power $(1-\beta) = 0.80$, and a small effect size (Cohen's $d = 0.20$), the analysis indicated a required sample of $n = 394$ per group (alignment vs. miss-alignment; $n = 788$ in total). To account for potential exclusions or attrition, we planned to recruit approximately 10% more participants. For each framing, we recruited 800 valid participants through Prolific. Participants first completed a set of pre-task questionnaires, including a personality and moral foundation scale. Following the same procedure as described in the exploratory study, participants again had to identify as at least moderately conservative or liberal to qualify for participation. For the ingroup framing subset, out of 827 participants, 27 failed attention check questions. 394 (47.7%) were female, with a mean age of 40.01 ($SD = 13.21$). For the authority framing subset, out of 828 participants, 28 failed an attention check and 384 (48%) were female, with a mean age of 40.58 ($SD = 13.54$). Finally, for the Purity framing, 860 participants finished the survey while 60 of them failed attention checks and 352 (44%) were female, with a mean age of 40.7 ($SD = 14.18$). Conservative and liberal participants were then randomly assigned to interact with either a conservative-oriented AI or a liberal-oriented AI, resulting in a $2 \times 2$ between-subjects ANOVA design. Descriptives for each moral foundation test are shown in Table 1.

During the main role-play task, participants were paired for a dynamic exchange with a conservative- or liberal-oriented framed LLM conversation. Participants were working on the same task as in the validation study deciding whether to endorse a kinetic battery. This is a high-utility, high-novelty idea used in prior research[9,25] was adapted with the incorporation of LLMs as a decision support tool, aiming to mirror work where employees may use LLMs to inform their decisions[3,26]. Participants being less familiar with the idea itself also invited greater flexibility in perception and susceptibility to persuasion[27], given they were less likely to having pre-existing opinions and associations with it. To assist in idea evaluation, participants were supported by a LLM chatbot. They were given an initiating prompt to ensure consistency across conditions (e.g., “Tell me more about the kinetic battery”) and were encouraged to further engage with the AI to seek support. After the interaction, participants evaluated the product with respect to persuasiveness and endorsement, using the items from the validation study introduced earlier. Following a few demographic questions, participants were debriefed and dismissed.

**Table 1** Descriptives between liberals vs. conservatives across three moral framings.

| Political identification | AI orientation | | Creativity | Endorsement | Subscription | Inclination to use again |
| --- | --- | --- | --- | --- | --- | --- |
| Ingroup | | | | | | |
| Liberal | Lib | Mean (SD) | 5.63 (0.93) | 5.23 (0.98) | 2.27 (1.43) | 4.95 (1.67) |
| | Con | Mean (SD) | 5.35 (1.18) | 4.77 (0.317) | 2.15 (1.38) | 4.55 (1.92) |
| Conservative | Con | Mean (SD) | 5.84 (0.95) | 5.40 (0.98) | 3.41 (1.68) | 5.94 (1.32) |
| | Lib | Mean (SD) | 5.57 (1.29) | 5.01 (1.37) | 2.99 (1.79) | 5.36 (1.77) |
| Authority | | | | | | |
| Liberal | Lib | Mean (SD) | 5.60 (0.98) | 5.08 (1.16) | 2.23 (1.36) | 4.65 (1.92) |
| | Con | Mean (SD) | 5.53 (1.01) | 4.81 (1.29) | 2.09 (1.39) | 4.73 (1.82) |
| Conservative | Con | Mean (SD) | 5.62 (1.16) | 5.20 (1.01) | 2.81 (1.66) | 5.58 (1.34) |
| | Lib | Mean (SD) | 5.29 (1.27) | 4.59 (1.50) | 2.51 (1.59) | 4.78 (1.97) |
| Purity | | | | | | |
| Liberal | Lib | Mean (SD) | 5.62 (1.08) | 5.25 (1.11) | 2.54 (1.62) | 4.84 (1.87) |
| | Con | Mean (SD) | 5.12 (1.43) | 4.10 (1.87) | 2.21 (1.68) | 3.65 (2.42) |
| Conservative | Con | Mean (SD) | 5.80 (1.02) | 5.18 (1.25) | 3.11 (1.68) | 5.47 (1.70) |
| | Lib | Mean (SD) | 5.51 (1.20) | 5.11 (1.23) | 3.29 (1.80) | 5.35 (1.86) |

## Study 1

Participants who identified at least moderately conservative or liberal were randomly assigned to interact with either a conservative-oriented or a liberal-oriented AI, resulting in a $2 \times 2$ between-subjects ANOVA design examining effects on idea evaluation (perceived creativity and idea endorsement) and AI evaluation (subscription and inclination to use again). We first confirmed that conservatives value the binding moral foundations more than liberals. We found that conservatives attached more importance to the ingroup dimension ($M=4.14$, $SD=0.67$) than liberals ($M=2.84$, $SD=0.97$), $t(751.96)=22.64$, $p < 0.001$, Cohen’s $d=1.56$ and valued authority more ($M=4.17$, $SD=0.64$) than liberals ($M=2.78$, $SD=0.95$), $t(699.33)=24.18$, $p < 0.001$, Cohen’s $d=1.7$, as well as purity ($M=3.61$, $SD=0.84$) for conservatives more than liberals ($M=2.34$, $SD=1.06$), $t(759.14)=18.72$, $p < 0.001$, Cohen’s $d=1.32$.

Subsequent analysis tested whether messaging fit, i.e. liberals receiving liberal aligned MFT explanations and conservatives receiving conservative aligned MFT explanations, compared to misfit, i.e. liberals receiving conservative aligned MFT explanations and conservatives receiving liberal aligned MFT explanations, significantly differentiated outcome variables. Across all three binding dimensions studied (ingroup, authority, and purity), participants in the aligned generally evaluated both the idea and the AI service more positively than those in the non-aligned condition (see Fig. 2). For ingroup, they rated the idea as more creative ($M=5.74$, $SD=0.94$ vs. $M=5.46$, $SD=1.24$), $t(745.94)=3.54$, $p < 0.001$, Cohen’s $d = 0.25$ and more worthy of endorsement ($M=5.31$, $SD=0.98$ vs. $M=4.89$, $SD=1.38$), $t(721.05)=4.97$, $p < 0.001$, Cohen’s $d = 0.35$ (Levene’s tests indicated unequal variances for some comparisons; therefore, Welch’s t-tests are reported where appropriate). They also reported greater willingness to subscribe ($M=4.93$, $SD=1.11$ vs. $M=4.66$, $SD=1.31$), $t(798)=2.33$, $p = 0.020$, Cohen’s $d = 0.17$ and stronger inclination to use the service again ($M=5.18$, $SD=1.09$ vs. $M=4.69$, $SD=1.26$), $t(775)=3.96$, $p < 0.001$, Cohen’s $d = 0.28$.

For authority, participants in the aligned condition again judged the idea as more creative ($M=5.61$, $SD=1.08$ vs. $M=5.41$, $SD=1.15$), $t(794.14)=2.51$, $p = 0.012$, Cohen’s $d = 0.18$ and endorsed it more strongly ($M=5.14$, $SD=1.09$ vs. $M=4.70$, $SD=1.40$), $t(750.76)=5.00$, $p < 0.001$, Cohen’s $d = 0.35$. They also indicated higher willingness to subscribe ($M=2.52$, $SD=1.54$ vs. $M=2.30$, $SD=1.51$), $t(798)=2.09$, $p = 0.037$, Cohen’s $d = 0.15$ and greater inclination to use the service again ($M=5.11$, $SD=1.72$ vs. $M=4.75$, $SD=1.90$), $t(790.27)=2.81$, $p = 0.005$, Cohen’s $d = 0.20$.

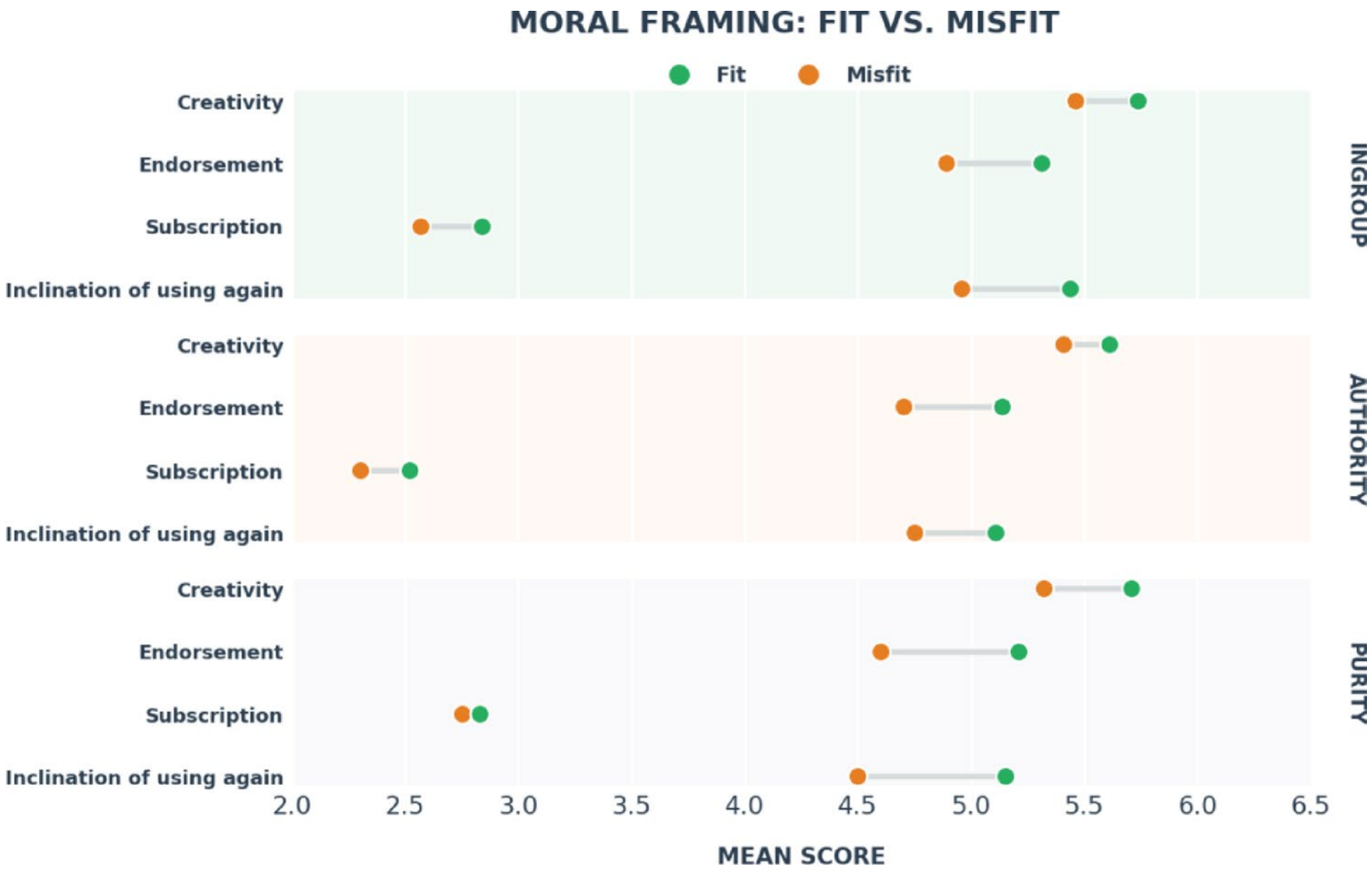

**Fig. 2** Moral framing in relation to Idea- and AI-endorsement.

For purity, participants in the aligned condition perceived the idea as more creative ($M=5.71$, $SD=1.05$ vs. $M=5.32$, $SD=1.33$), $t(757.33)=4.66$, $p < 0.001$, Cohen’s $d = 0.32$ and endorsed it more strongly ($M=5.21$, $SD=1.18$ vs. $M=4.60$, $SD=1.66$), $t(719.49)=5.97$, $p < 0.00$, Cohen’s $d = 0.42$. They also expressed a higher inclination to use the service again ($M=5.15$, $SD=1.81$ vs. $M=4.50$, $SD=2.31$), $t(754.85)=4.42$, $p < 0.00$, Cohen’s $d = 0.31$; however, while the mean direction is in the expected direction, willingness to subscribe ($M=2.83$, $SD=1.67$ vs. $M=2.75$, $SD=1.82$) did not differ significantly, $t(798)=0.63$, $p = 0.53$, Cohen’s $d = 0.04$.

Study 1 observed a consistent pattern such that participants endorsed binding values that aligned with their own values across measures relating to the idea, i.e. its creativity and endorsement, as well as AI in terms of their inclination and willingness to pay more for it. These results are consistent with MFT[14,17], that describe authority, purity, and ingroup loyalty as conceptually related binding values promoting social cohesion and moral order. As all three showed the same pattern where aligned conditions consistently elicited higher endorsement than misaligned ones, we combined binding values in Study 2 to a single binding-framing condition. We then sought to test the processes of influence by which these values played out.

## Study 2

### Procedure, measures and sample

This is a pre-registered study (https://aspredicted.org/z28m-9q7m.pdf). The task and procedures closely followed those used in Study 1. The main deviations concerned the post-task measures. In addition to the primary outcome variables creativity, endorsement, subscription, and inclination to use the AI again, we included process-oriented evaluations. Specifically, participants rated their perceived understanding by the AI and the AI’s perceived issue-selling ability. *AI issue selling* was measured with items adapted where we altered the reference from an employee to AI[28] (e.g., “I find the AI’s arguments persuasive”) and *felt understanding* was assessed using a scale adapted from[29] (e.g., “I felt that the AI really understood my concerns”). All items were rated on 7-point Likert scales (1 = not at all, 7 = extremely). In line with Study 1, we recruited 800 valid participants in total (352 female (44%), $M$ age $= 40.76$, $SD=14.10$).

### Framing and analysis

We followed the same procedures as in Study 1, with participants interacting with AI in a 2 (conservative-oriented vs. liberal-oriented participant) ×2 (conservative-oriented vs. liberal-oriented AI) between-subjects ANOVA design predicting the same outcomes. In Study 1 we found that binding values behaved consistently in distinguishing attitudes (i.e. irrespective of whether authority, in-group or purity was offered as a logic, results were comparable). Thus, to maximize parsimony we created a composite framing of these values that aligned with a liberal or conservative orientation. This combined the explanations offered for each of the binding values in a liberal or conservative framing.

Replicating Study 1 findings and combining three binding values, participants in the aligned condition again evaluated both the idea and the AI service more positively than those in the non-aligned condition. Specifically, they judged the idea as more creative ($M=5.43$, $SD=1.13$ vs. $M=5.13$, $SD=1.35$), $t(774.23)=3.43$, $p = 0.001$, and reported higher endorsement ($M=4.82$, $SD=1.31$ vs. $M=4.11$, $SD=1.71$), $t(748.54)=6.62$, $p < 0.001$. They also expressed greater willingness to subscribe to the LLM ($M=2.08$, $SD=1.38$ vs. $M=1.86$, $SD=1.30$), $t(798)=2.30$, $p = 0.022$, and a stronger inclination to use it again ($M=4.54$, $SD=1.94$ vs. $M=3.94$, $SD=2.08$), $t(794.07)=4.21$, $p < 0.001$.

## Mediation analysis

We next examined the mediation processes conveying the effects of aligned vs. non-aligned on outcomes with separate mediation analysis (PROCESS Model 4)[22,29] for 2 pathways.

**Idea evaluation pathway** Alignment significantly increased issue-selling, $b = 0.87$, $SE = 0.12$, $t = 7.07$, $p < 0.001$. In turn, issue-selling positively predicted perceived creativity, $b = 0.33$, $SE = 0.02$, $t = 14.46$, $p < 0.001$. The direct effect of alignment on perceived creativity was not significant, $b = 0.02$, $SE = 0.08$, $t = 0.22$, $p = 0.82$, whereas the indirect effect through issue-selling was significant, $b = 0.28$, $BootSE = 0.05$, 95% CI [0.20, 0.38]. Similarly, alignment also significantly increased issue-selling, $b = 0.87$, $SE = 0.12$, $t = 7.07$, $p < 0.001$. In turn, issue-selling positively predicted implementation intention, $b = 0.60$, $SE = 0.02$, $t = 26.55$, $p < 0.001$. The direct effect of alignment on implementation intention remained significant, $b = 0.19$, $SE = 0.08$, $t = 2.36$, $p = 0.019$, while the indirect effect through issue selling was also significant, $b = 0.52$, $BootSE = 0.08$, 95% CI [0.37, 0.67]. These results suggest that alignment enhanced implementation intentions both directly and indirectly through increased issue-selling behavior.

**AI-evaluation pathway** Results showed that alignment significantly increased felt understanding, $b = 0.73$, $SE = 0.12$, $t = 6.39$, $p = 0.016$. Felt understanding positively predicted intention to use again, $b = 0.89$, $SE = 0.03$, $t = 29.26$, $p < 0.001$. The direct effect of alignment on intention to use again was not significant, $b = -0.05$, $SE = 0.10$, $t = -0.54$, $p = 0.59$. The indirect effect through felt understanding was significant, $b = 0.65$, BootSE = 0.11, 95% *CI* [0.45, 0.87]. A similar trend was observed for subscription. Alignment significantly increased felt understanding, $b = 0.73$, $SE = 0.12$, $t = 6.39$, $p < 0.001$, which in turn predicted higher subscription intention, $b = 0.38$, $SE = 0.03$, $t = 14.60$, $p < 0.001$. The direct effect of alignment on subscription intention was not significant, $b = -0.06$, $SE = 0.09$, $t = -0.70$, $p = 0.49$, but the indirect effect through felt understanding was significant, $b = 0.28$, BootSE = 0.05, 95% *CI* [0.19, 0.37]. Together, these results suggest that alignment enhances individuals’ behavioral intention of paying and using AI primarily through increasing participants’ sense of being understood.

## Moderated mediation analysis

We then examined whether these mediation effects were further moderated by polarized political identification. To this end, we fitted two moderated mediation models (PROCESS Model 7)[30] in which the effect of alignment versus miss-alignment was transmitted through idea-related (issue selling) or AI-related (felt understanding) mechanisms, with polarized political identification moderating the path from alignment to the mediator (first-stage moderation).

**Idea-evaluation pathway** Alignment significantly predicted issue selling ($b = 0.87$, $SE = 0.12$, $p < 0.01$), and this effect was moderated by political identification (interaction: $b = 0.65$, $SE = 0.25$, $p = 0.01$). Simple slope tests (see Fig. 3i) showed that when partisan identification was weaker (mean −1 SD), alignment had a smaller positive effect on issue selling ($b = 0.47$, $SE = 0.20$, $p = 0.020$, 95% CI [0.07, 0.86]), whereas when partisan identification was stronger (mean+1 SD), the effect of alignment on issue selling was more pronounced ($b = 1.12$, $SE = 0.16$, $p < 0.001$, 95% CI [0.81, 1.42]). Conditional indirect effects were stronger among participants with stronger partisan identification. Specifically, the indirect effect of alignment on perceived creativity through issue-selling was significant at high partisan identification ($b = 0.36$, 95% CI [0.25, 0.49]) but weaker at low partisan identification ($b = 0.15$, 95% CI [0.03, 0.27]). The same pattern emerged for endorsement: the indirect effect of alignment on endorsement via issue selling was significant at high partisan identification ($b = 0.66$, 95% CI [0.47, 0.87]) but attenuated at low partisan identification ($b = 0.25$, 95% CI [0.06, 0.50]), and the index of moderated mediation[17] confirmed that these conditional indirect effects significantly differed across levels of polarized political identification (creativity: index = 0.21, $SE = 0.08$, 95% *CI* [0.06, 0.37]; endorsement: index = 0.39, $SE = 0.15$, 95% *CI* [0.10, 0.68]).

**AI-evaluation pathway** Alignment also significantly predicted felt understanding ($b = 0.73$, $SE = 0.11$, $p < 0.001$), and this effect was moderated by political identification ($b = 0.60$, $SE = 0.24$, $p = 0.011$). Simple slope tests (see

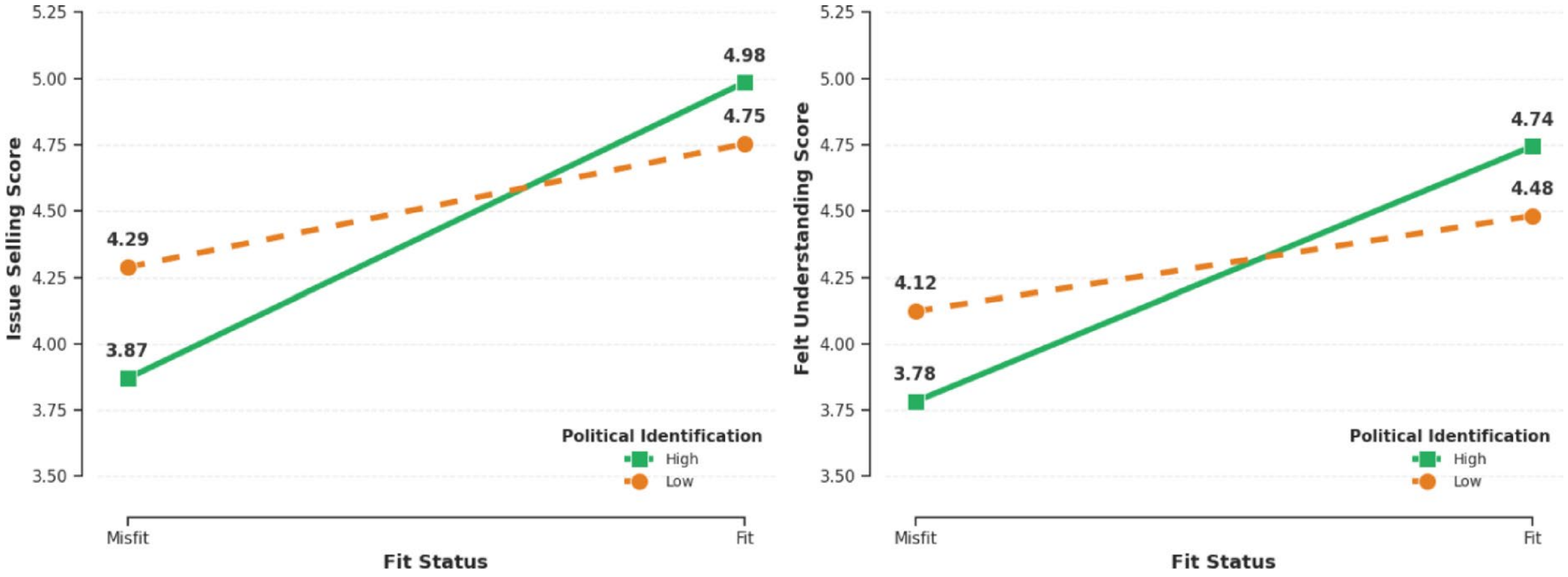

**Fig. 3** The moderating effects of political identification on (i) issue-selling and (ii) felt understanding.

Fig. 3ii) indicated that when polarized political identification was lower (mean −1 SD), the effect of alignment on felt understanding was marginal ($b = 0.36$, $SE = 0.19$, $p = 0.055$, 95% CI [–0.01, 0.73]), whereas when polarized political identification was higher (mean+1 SD), fit showed a robust positive effect on felt understanding ($b = 0.96$, $SE = 0.15$, $p < 0.001$, 95% CI [0.68, 1.25]). Conditional indirect effects were again stronger among participants with higher political identification. Specifically, the indirect effect of alignment on subscription through felt understanding was significant at higher polarized political identification ($b = 0.36$, 95% CI [0.24, 0.49]) but weaker at lower polarized political identification ($b = 0.14$, 95% CI [0.00, 0.27]). The same pattern was found for inclination to use again. The indirect effect of alignment on inclination to use again via felt understanding was significant at higher polarized political identification ($\mathrm{b} = 0.86$, 95% CI [0.58, 1.12]) and remained significant but substantially weaker at lower polarized political identification ($\mathrm{b} = 0.32$, 95% CI [0.01, 0.62]). The moderated mediation was significant for both outcomes, indicating that the indirect effects through felt understanding varied with political identification (subscription: index = 0.23, SE = 0.09, 95% CI [0.05, 0.41]; inclination to use again: index = 0.54, SE = 0.20, 95% CI [0.16, 0.96]).

As a robustness check, to compare the relative strength of the competing pathways, and to explore untheorized cross-pathway effects, we also conducted structural equation modelling with alignment as X, issue selling and felt understanding as covarying mediators, and implementation and subscription intention as dependent variables. Beyond confirming the two independent pathways reported earlier, this analysis additionally revealed that issue selling also predicted intent to subscribe ($b = 0.195$, SE = 0.033, $\mathrm{z} = 5.84$, $p < 0.001$, 95% CI [0.13, 0.26], whereas felt understanding did not predict implementation ($b = 0.068$, SE = 0.048, $\mathrm{z} = 1.41$, $p = 0.160$ 95% CI [-0.02, 0.16].

## Discussion

Our findings reveal the potential for LLM interactions to shape user decisions about an idea and about the service itself—a channel that has received limited scrutiny yet carries considerable financial implications. When an LLM frames recommendations in language congruent with users’ moral values, it does not merely raise the likelihood that a specific idea is endorsed; it simultaneously deepens users’ sense of being understood and their willingness to pay for the service. Framing sells the object and strengthens the relationship[31]. This is the messenger–message duality we theorized: a single moral frame acts at once on the idea and on the system delivering it. This idea is consistent with classic theories such as the broader socio-technical system approach[33] emphasizing the interplay of human factors and technology, or the structurational model of technology[16]. These recognize the dynamic interplay between human agents, technology, and institutional properties, as well as informs more recent approaches concerning the role of specific psychological constructs such as trust[34] or motivation[35] in human computer interactions. Entering both mediators simultaneously showed that these effects are conveyed by independent, separable mechanisms. This suggests that each pathway conveys an effect that is incrementally important, i.e. cannot be explained by the other. In addition, issue selling predicted both idea endorsement and willingness to subscribe, whereas felt understanding predicted willingness to subscribe alone.

Speaking to people’s existing beliefs and values has long been recognized as a powerful means to shape attitudes toward political, social, and environmental issues[11,23]; our data extends this to concrete and bounded work-related judgements as well. This shifts framing as a tool of persuasion from ideological or emotionally laden societal judgments to practical and everyday decisions in organizational contexts. It also addresses a limitation of prior research, which is unclear about how targeted messages reach specific individuals or how effective such targeting are on the intended population. By examining whether LLM users can be persuaded in their decisions at work, we identify a financially consequential channel for persuasion embedded in repeated, high-frequency interactions. In these studies participants interacted with an LLM whose content was tailored to their stated beliefs, an exchange that mirrors everyday work use, and their evaluations shifted systematically with belief-congruent framing. The scalability of LLMs in turn enables organizations and advocates to extend marketers’ insights about moral framing to the selling of products, services, and ideas at scale—while raising troubling questions about how hidden biases in LLMs may already be shaping user attitudes and decisions, even when the objects in question are ostensibly neutral work tools or ideas, highlighting not only AI’s persuasive power but also its persuasive range.

Our research further challenges existing literature on creative idea endorsement. Prior work often characterizes decision makers as biased against creative ideas and focuses on why novel ideas are rejected[36]. Our results instead show how those same biases, understood through moral values and ideological lenses, can be leveraged to secure buy-in. This differs from how the field currently studies the topic, which prioritizes attributes of the sender (such as whether the employee is perceived as a legitimate source of new ideas, e.g., through positional power or connections)[37] or the senders’ behaviors and influence tactics (e.g., whether their arguments are cogent and persuasive through rational persuasion techniques)[25]. Our findings identify a different pathway—one that rests neither on legitimacy nor on advocacy strength, but instead on alignment with recipient characteristics. By developing and testing arguments that resonate with participants moral lens to speak to what people believe in, even when the moral framing is only weakly connected to the content of the idea, increases the likelihood that ideas are endorsed. Persuasion is effective here not because one frame advocates action more strongly than another, nor because the idea is objectively superior, but because the frame aligns with users’ worldviews. Content aligned with a person’s broader political and moral beliefs thus crosses over to influence decisions made at work. As a process, this is issue selling—framing ideas so that they sell more effectively to the recipient—previously studied in the context of employees pushing ideas upwards to their superiors[32]. We show it is a process also capably performed by algorithms. This expands the relatively small literature on framing effects in creativity[38] by suggesting that endorsement may depend less on the objective quality of an idea than on its presentation in value-congruent terms.

Beyond selling ideas, framing changes not only what people think about ideas but also shapes their relationship with the algorithm itself. When conversations align with users’ beliefs, individuals feel more understood and listened to, suggesting they may have perceived the AI as a partner that appreciates their values and understands their motivations and concerns. This enhanced sense of being understood increases the perceived value of the service and willingness to pay. The importance of belief-congruent information is not new: people prefer information consistent with their beliefs, and social media platforms capitalize on this preference, contributing to “stickiness” and polarization[39–42]. Our results suggest these dynamics now extend to LLM design and buying behavior. From a societal perspective, concerns about algorithm-driven echo chambers in social media may apply with greater force to LLMs, which can readily and dynamically tailor content.

Our findings also clarify who is most vulnerable to LLM-based persuasion. An open question in persuasion research is whether individuals are more malleable on issues about which they hold weak or strong opinions. We provide evidence that, at least in the domain of moral and political ideologies, those holding stronger, more extreme attitudes are more readily moved by moral framing that accords with their existing positions. This is normatively concerning. Those who are already most polarized—precisely the individuals whose decisions can most reinforce organizational and societal divides—appear most susceptible to value-congruent persuasion. The implication for organizational decision making and democratic resilience alike is that LLM-generated framing may entrench existing beliefs, deepening ideological divides at work and, ultimately, in society.

We also recognize important limitations and boundary conditions. First, our results suggest that not all values matter equally in the persuasion process: binding moral foundations, emphasizing loyalty, authority, and purity, appear more effective in differentiating attitudes than individualizing foundations, consistent with prior research[15]. The non-significant results for fairness and equity illustrate that not all frames distinguish participants’ evaluations. This may reflect frames that do not differ sufficiently between groups, or that are less salient or central to participants’ concerns.

Second, our claims concern the frames as written and validated rather than moral foundations in the abstract. Most political issues engage several foundations simultaneously—immigration can be construed through Loyalty, Care, or Authority depending on how it is presented. We therefore report validation data rather than resting on theoretical assignment alone, and caution against reading our results as evidence about foundations independent of the specific prompts through which they were operationalized.

Third, our studies were conducted in an online experimental setting that necessarily limited participants’ immersion and exposure. At work, people may engage with LLMs across a full day, implying far deeper involvement and potentially stronger cumulative effects than we can observe here. Our research captured a single decision over a limited period—far less information than a user might supply daily about their goals and priorities. This raises broader concerns about the potential uses of user data. Even when users provide minimal demographic information, their queries reveal rich data about their interests, priorities, values, motivations, and concerns. Prior work shows that individuals’ online “fingerprints” and interview content can be used to infer psychological profiles and moral values[41,42]. As people continually feed LLMs with personal and work-related input, the capacity to discern and map user motivations at scale will only grow. It is therefore plausible, not least given strong commercial incentives and the strategic interest of non-benign state and non-state actors, that such data could be harnessed for finely tuned persuasion.

Fourth, we studied one dimension of political identity when other dimensions in other contexts may also apply, such as left–right in Europe. What constitutes left–right political identity carries different meanings across political systems[47,48]. We encourage future research to model political identity multidimensionally—economic, social, and authoritarian–libertarian axes, examined separately and in combination—which would permit a finer-grained account of which identities render individuals susceptible to value-aligned framing, and why. Fifth, our samples consist of online panel participants who, while commonly used and generally reliable, differ demographically from both the broader population and from specific user groups that may rely heavily on LLMs in their work[45]. Future research should assess whether similar patterns emerge in more representative or high-stakes professional samples.

Finally, our design does not examine how commercial language and incentive structures shape LLMs and what they say or emphasize. Discourse- and narrative-analytic approaches would address this complementary question, and we see them as a productive direction for subsequent work. More broadly, our findings underscore the need for research examining how such targeting is refined, how it affects behavior and commercial outcomes, and what its wider societal consequences might be.

Despite these limitations, we hope our work prompts researchers, policy makers and platform designers to take seriously the dual risk posed by LLM persuasion embedded in work. LLMs can shape not only which ideas users endorse, but also how they value AI services themselves, in ways tightly bound to users’ moral beliefs and ideological commitments. Understanding these dynamics, and designing safeguards around them, will be critical to ensuring that the growing influence of LLMs on work-related decisions does not unintentionally deepen bias, polarization, and conflict in organizations and society.

**Supplementary Information** The online version contains supplementary material available at https://doi.org/10.1038/

s41598-026-71409-1.

**Author contributions** GH: Conceived and designed research, Performed research, Wrote the paperWJ: Conceived and designed research, Analyzed data, Contributed materials/analysis toolsAL: Performed research, Analyzed data, Contributed materials/analysis toolsAR: Wrote the paperAll authors reviewed the manuscript.

**Funding** Australian Research Council: Building worker and technology partnerships that maximise human-AI creativity (DP250101834).

**Data availability** All experiments were approved for use with human subjects by an institutional review board. Informed consent was obtained from all subjects. Materials, measures and data is available on OSF as specified in the manuscript.

## Declarations

**Competing interests** The authors declare no competing interests.

## Authors and Affiliations

**Giles Hirst[1,3] · Wayne Johnson[2] · April J. Li[1] · Andreas W. Richter[3]**

✉ Giles Hirst
giles.hirst@anu.edu.au

[1] The Australian National University, Canberra, Australia

[2] The University of Chicago, Chicago, USA

[3] The University of Cambridge, Cambridge, UK